\ifdefined\pdfobjcompresslevel
\fi

\documentclass[journal,twoside,web]{ieeecolor}

\usepackage{generic}
\usepackage{cite}
\usepackage{amsmath,amssymb,amsfonts}
\usepackage{algorithm}
\usepackage{algorithmic}
\usepackage{graphicx}
\usepackage{textcomp}
\usepackage{booktabs}
\usepackage{tabularx}
\usepackage{colortbl}
\usepackage{multirow}
\usepackage{sansmath}
\usepackage{hyperref}
\usepackage{placeins}
\usepackage{jbhi_compat}

\hypersetup{hidelinks}

\definecolor{tablehighlight}{gray}{0.94}
\newcolumntype{Y}{>{\centering\arraybackslash}X}
\newcommand{\octtablefont}{\sffamily\sansmath}
\newcommand{\tblbest}[1]{\textbf{#1}}
\newcommand{\tblsecond}[1]{\underline{#1}}
\newcommand{\tblcheck}{\ensuremath{\checkmark}}
\newcommand{\tblcross}{\ensuremath{\times}}
\newcommand{\tblsig}[1]{\rlap{\textsuperscript{#1}}}
\newcommand{\tblsignificancenote}{%
    \par\vspace{3pt}%
    {\footnotesize\raggedright\color{black}%
    Stars: one-sided paired patient-bootstrap comparisons of five-seed
    probability-averaged ensembles vs. Lumine;
    $*\,p<0.05$, $**\,p<0.01$, $***\,p<0.001$.
    \par}}

\def\BibTeX{{\rm B\kern-.05em{\sc i\kern-.025em b}\kern-.08em
    T\kern-.1667em\lower.7ex\hbox{E}\kern-.125emX}}

\begin{document}

\title{Deformation as Evidence: Registration-Guided Change Detection in Longitudinal Retinal OCT}

\author{Tianze Tang, Jos\'{e} Morano, Marzieh Oghbaie, Botond Fazekas,
Qing Liu, G\"unther Weigert, Wolf B\"uhl, Stefan Sacu, and Hrvoje Bogunovi\'{c}%
\thanks{\raggedright The financial support by the Christian Doppler Research Association, Austrian Federal Ministry of Economy, Energy and Tourism, the National Foundation for Research, Technology and Development, and Heidelberg Engineering is gratefully acknowledged.}%
\thanks{\raggedright Corresponding author: Hrvoje Bogunovi\'{c}
(e-mail: \mbox{hrvoje.bogunovic@meduniwien.ac.at}).}%
\thanks{\raggedright Tianze Tang, Jos\'{e} Morano, Marzieh Oghbaie, Botond Fazekas,
and Hrvoje Bogunovi\'{c} are with the Christian Doppler Laboratory for Artificial Intelligence in Retina, Center for Medical Data Science, and the Comprehensive Center for AI in Medicine, Medical University of Vienna, 1090 Vienna, Austria.}%
\thanks{\raggedright Qing Liu is with the Department of Physics and Technology, UiT The Arctic University of Norway, Norway, and the Centre for Machine Vision and Signal Analysis, University of Oulu, Finland.
(e-mail: \mbox{qing.liu@uit.no}).}
\thanks{\raggedright G\"unther Weigert, Wolf B\"uhl, and Stefan Sacu are with Department of Ophthalmology, Medical University of Vienna, 1090 Vienna, Austria
(e-mail: \mbox{stefan.sacu@meduniwien.ac.at}).}}

\maketitle
\thispagestyle{headings}

\begin{abstract}
Detecting change between images acquired at two time points requires separating changes of interest from pseudo-changes introduced by differences in acquisition and alignment. In longitudinal retinal optical coherence tomography, this challenge arises when determining whether disease activity has decreased, remained stable, or worsened between two examinations: differences in retinal orientation, visible area, and local alignment coexist with, and can obscure, pathological change. Direct image-pair classifiers must resolve this ambiguity implicitly, whereas registration is conventionally used only to align images before comparison. We propose a registration-guided framework that addresses geometric variation explicitly and uses the estimated intervisit deformation as evidence of change. Anatomical standardization first flattens each scan and masks nonretinal background; an unsupervised registration network then estimates dense intervisit deformation; and a dual-stream classifier combines image features with displacement and divergence maps to predict the direction of activity change. Under a unified training protocol, the framework outperformed five reproduced baselines on a public longitudinal dataset for neovascular age-related macular degeneration, achieving a macro-averaged F1 score of 0.86. Without any retraining or fine-tuning, external validation on an in-house central serous chorioretinopathy cohort and a public dataset containing diabetic retinopathy and diabetic macular edema achieved macro-averaged F1 scores of 0.73 and 0.63, respectively. These results indicate that registration-derived geometry provides evidence of change that complements image appearance, beyond its conventional role in alignment.
\end{abstract}

\begin{IEEEkeywords}
Change detection, deformation, image registration, longitudinal imaging,
optical coherence tomography.
\end{IEEEkeywords}

\section{Introduction}
\label{sec:introduction}

\IEEEPARstart{D}{etecting} change between images of the same scene
acquired at different times is a recurring problem in image analysis,
arising in remote sensing, video surveillance, and serial medical
imaging~\cite{radke2005survey,patriarche2004review}. Its central difficulty
is that observed differences between the two images combine the changes of
interest with pseudo-changes introduced by differences in illumination,
acquisition conditions, and alignment~\cite{radke2005survey}. Misregistration
alone can produce differences that resemble real change; in remote sensing,
registration errors of a fraction of a pixel already cause substantial
change-detection errors~\cite{dai1998misregistration}.

Two strategies have dominated. The first aligns the images and then
compares them, treating registration as a preprocessing step whose residual
differences are attributed to change~\cite{radke2005survey,patriarche2004review}.
The second learns change directly from image pairs with Siamese, attention,
or transformer
architectures~\cite{daudt2018fcsiam,chen2022bit,li2020siamese}; correspondence
between the two images is then either assumed from prior co-registration or
learned implicitly together with the change decision. In neither strategy is
the estimated geometry itself used as evidence of change. Computational
anatomy offers a complementary view, in which the deformation that maps one
anatomy onto another is itself a measure of anatomical
difference~\cite{ashburner1998dbm,chung2001dbm}. This view suggests that,
when the changes of interest have a geometric component, registration can
contribute evidence of change in addition to alignment.

\begin{figure*}[!t]
\centering
\includegraphics[width=\textwidth]{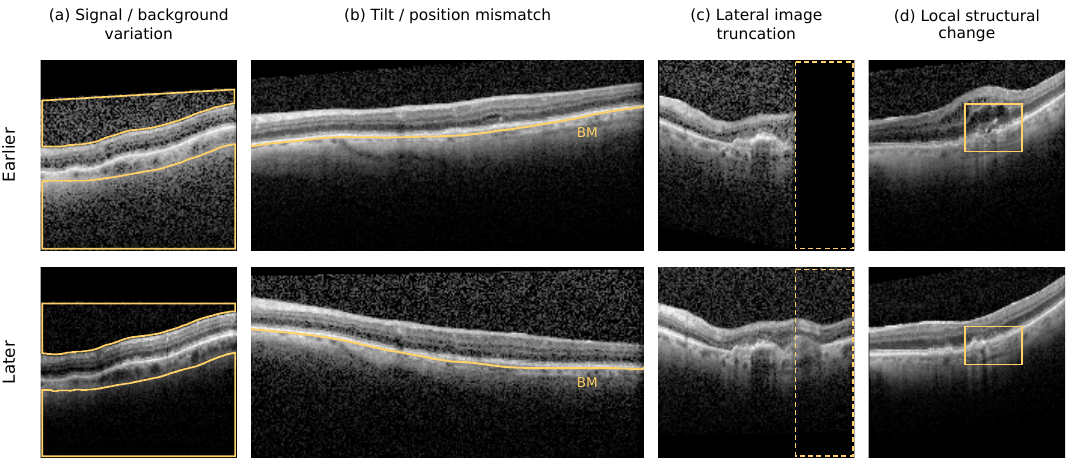}
\caption{Sources of intervisit image differences in four illustrative
longitudinal nAMD pairs from the public MARIO dataset. Rows correspond
to the earlier and later visit scans. Columns highlight (a) background
signal variation, with the upper and lower background regions outlined;
(b) retinal tilt and position differences, with Bruch's membrane (BM)
curves overlaid; (c) right-side truncation in the earlier scan, with the
same lateral region marked in both visits; and (d) local anatomical
change. Annotations in yellow highlight the indicated regions and BM
boundary; original intensities and pixel aspect ratios are retained.}
\label{fig:change_detection_challenges}
\end{figure*}

Longitudinal optical coherence tomography (OCT) of the retina is a
demanding instance of this problem. OCT is central to monitoring disease
activity and treatment response in prevalent diseases such as neovascular
age-related macular degeneration
(nAMD)~\cite{schmidt2017oct,schmidt2022fluid} and diabetic macular edema
(DME), where the relevant clinical question is whether disease activity has
decreased, remained stable, or increased since the previous visit.
Automated assessment of this transition can support longitudinal review,
treatment-response assessment, and prioritization of cases requiring closer
inspection, a need distinct from single-visit diagnosis or severity
grading~\cite{kermany2018diagnoses,li2020siamese}. It is commonly formulated
as classifying pairs of OCT B-scans acquired at two visits of the same eye
as reduced, stable, or worsened~\cite{zeghlache2025mario}, that is, as
image-level change detection with a directional outcome. Intervisit image
differences arise from both disease-related anatomical changes and
variations in acquisition and imaging
conditions~\cite{pan2023retinaloctreg}.
Fig.~\ref{fig:change_detection_challenges} illustrates the latter as
background signal variation (a), retinal tilt and position differences (b),
and lateral image truncation (c), alongside local anatomical change (d).
These factors can coexist, so observed image differences cannot be
interpreted directly as changes in disease activity. Moreover, the
emergence or resolution of fluid can create regions without a counterpart
at the other visit, complicating anatomical
correspondence~\cite{andresen2024fluidregnet}.

Existing approaches to longitudinal OCT mirror the general strategies
above. Biomarker-based monitoring quantifies predefined findings, such as
retinal fluid compartments, and compares measurements between
visits~\cite{schmidt2022fluid}; it is interpretable, but its scope depends
on the selected biomarkers and the reliability of their extraction. Direct
paired-image models learn change from image appearance using Siamese
encoders, feature differences, attention, or
fusion~\cite{zeghlache2025mario}, with correspondence learned implicitly.
An activity-change label supervises the final prediction but does not
specify which local structures correspond between visits, so the classifier
must separate residual misalignment from pathological change within the
same comparison. At the same time, changes in disease activity have
structural effects on the retina: fluid accumulation or resolution alters
tissue thickness, contour, and local spatial relationships, as observed in
nAMD, central serous chorioretinopathy (CSC), and diabetic eye
disease~\cite{schmidt2022fluid,gerendas2018csc,prabhushankar2022olives}.
Longitudinal OCT therefore combines strong geometric nuisance with disease
change that is itself partly geometric, making it well suited to examining
whether registration-derived geometry can serve as evidence of change.

We hypothesize that explicitly separating geometric nuisance from
disease-related change, and using the estimated intervisit deformation as
an input to change classification, improves the recognition of activity
change while reducing sensitivity to acquisition variation. We test this
hypothesis with a three-stage registration-guided framework for
B-scan-level activity-change classification. First, anatomical
standardization uses retinal-layer segmentation to flatten each scan
relative to Bruch's membrane (BM) and suppress nonretinal background,
removing global pose and background variation. Second, an unsupervised
VoxelMorph-style registration network estimates dense intervisit
deformation without activity-change
labels~\cite{balakrishnan2019voxelmorph}. Third, a dual-stream classifier
combines features from the standardized image pair with features from
displacement and divergence maps, so that deformation is interpreted as
evidence of change while image appearance retains changes that deformation
cannot represent, such as newly appearing fluid.

We consider three ordered categories: \textit{Reduced}, \textit{Stable},
and \textit{Worsened}. We evaluate this formulation on the public MARIO
longitudinal dataset for nAMD, whose Challenge Task~1 concerns intervisit
activity change~\cite{quellec2025mario_dataset,zeghlache2025mario}. We also assess generalization to an in-house CSC
cohort~\cite{gerendas2018csc} and the public OLIVES
dataset~\cite{prabhushankar2022olives}, which contains images from patients
with diabetic retinopathy (DR) and DME. For external validation, the
models trained on MARIO are applied directly, without retraining,
fine-tuning, or recalibration on either external cohort. The specific label definitions for each cohort are
described in the Data section.

The main contributions are as follows:
\begin{itemize}
\item We formulate longitudinal change detection as an explicit separation
of geometric nuisance from disease-related change, in which registration
contributes evidence of change beyond aligning images before comparison.
\item We instantiate this formulation for longitudinal OCT with anatomical
standardization, a registration model trained without activity-change
labels, and a dual-stream classifier that integrates image appearance with
displacement and divergence maps.
\item We demonstrate improved classification performance over five
reproduced baselines on MARIO under a common training protocol. External
validation on CSC and OLIVES, two cohorts with different diseases and
change endpoints, shows that the MARIO-trained model generalizes without
any adaptation and significantly outperforms the strongest image-based
baseline, supporting the value of registration-derived geometry across
disease cohorts.
\end{itemize}

\section{Related Work}
\label{sec:related_work}

\subsection{Change Detection Across Imaging Domains}

Change detection between images acquired at different times has been
studied extensively in remote sensing, video surveillance, and medical
imaging~\cite{radke2005survey}. Classical pipelines first apply geometric
and radiometric adjustment and then decide which differences constitute
change, using difference images, statistical tests, or predictive
models~\cite{radke2005survey}. Registration in these pipelines makes the
images comparable, and its errors propagate directly into the change
decision: residual misregistration produces differences that are difficult
to separate from real change~\cite{dai1998misregistration}. Deep
change-detection networks replaced hand-designed comparison with learned
representations. Fully convolutional Siamese networks extract features from
both images with shared weights and compare them through concatenation or
feature differences~\cite{daudt2018fcsiam}, and transformer-based models
capture context across the two images in a compact token
space~\cite{chen2022bit}. These models are typically trained and evaluated
on co-registered image pairs, so geometric variation is assumed to be
removed beforehand or absorbed implicitly by the learned comparison.

Serial medical imaging shares this structure. Automated change detection in
serial brain imaging has been approached through image subtraction after
registration, deformation analysis, and volumetric measurement, with the
recurring need to separate acquisition-related differences from
disease-related change~\cite{patriarche2004review}. Learning-based methods
address both pair-level and region-level targets. Li \emph{et al.} used
Siamese networks to assess continuous disease severity and its
longitudinal change in retinal photographs for retinopathy of prematurity
and knee radiographs for osteoarthritis~\cite{li2020siamese}.
Gessert \emph{et al.} proposed an attention-guided two-path network for
segmenting new and enlarging multiple sclerosis lesions in longitudinal
brain MRI, allowing information exchange between the two time-point
processing paths~\cite{gessert2020lesionactivity}. Our task is a pair-level
target with a directional outcome, and its inputs contain substantial
geometric variation that cannot be assumed to be removed by
co-registration. This motivates handling geometry explicitly rather than
leaving it to the learned comparison.

\subsection{Longitudinal OCT Analysis}

In retinal OCT, longitudinal analysis supports monitoring of disease
activity and treatment response~\cite{schmidt2017oct,schmidt2022fluid}.
Single-image classification~\cite{kermany2018diagnoses} and retinal-layer
and fluid segmentation~\cite{roy2017relaynet} describe disease status or
anatomical structures, whereas longitudinal learning additionally uses
information across visits to learn temporal representations.
Rivail \emph{et al.} modeled disease progression in OCT through
longitudinal self-supervised learning~\cite{rivail2019longitudinal}.
3DTINC exploited temporal information through non-contrastive learning
and used the learned representations to predict future conversion to
nAMD~\cite{emre2024_3dtinc}. These studies show how longitudinal data can
provide supervision for representation learning. Learning from historical
examinations, forecasting future progression, and classifying activity
change between two observed visits nevertheless have different targets.

The MARIO challenge advanced nAMD activity-change classification from
paired OCT B-scans~\cite{zeghlache2025mario}. Existing approaches mainly
model intervisit relationships through feature differences, image or
feature fusion, and attention-based interactions. Ding used a shared
ConvNeXt encoder and explicit feature differences~\cite{ding2025mario}.
Zhang \emph{et al.} combined early- and late-fusion convolutional
classifiers in an ensemble~\cite{zhang2025mario}, while Emre \emph{et al.}
combined late fusion of shared RETFound features with a
biomarker-pretrained Swin model~\cite{emre2025mario}. Other approaches
aggregate ConvNeXt features through attention~\cite{hao2025mario} or use
bidirectional cross-attention to fuse OCT-pretrained representations from
neighboring B-scans~\cite{beltran2025mario}. These methods follow the learned-comparison paradigm of general change
detection and primarily learn spatial relationships within image or
feature comparison. When
corresponding tissues are spatially displaced, the compared features can
reflect both anatomical misalignment and disease change, while pair-level
classification labels do not identify the source of each local difference.
Independent estimation of spatial correspondence can therefore provide
explicit geometric information to complement paired-image comparison.
Our framework addresses part of the acquisition variation through
anatomical standardization and jointly uses estimated deformation and
image appearance for activity-change classification.

\subsection{Registration and Deformation as Evidence of Change}

Medical image registration establishes spatial correspondence between
images acquired at different times, viewpoints, or imaging
conditions~\cite{sotiras2013survey}. Classical methods typically optimize
image similarity subject to transformation
regularization~\cite{sotiras2013survey,rueckert1999ffd}, whereas learned
methods predict dense transformation fields with a network. VoxelMorph
uses image similarity to supervise alignment and deformation
regularization to constrain the field, enabling training without
correspondence annotations~\cite{balakrishnan2019voxelmorph}.
Diffeomorphic integration further promotes smooth, invertible
transformations~\cite{dalca2019diffeomorphic}.

Beyond alignment, deformation has a long history as a measure of
anatomical difference. Deformation-based morphometry characterizes
anatomical differences through the deformation fields that map images onto
one another~\cite{ashburner1998dbm}, and related statistical frameworks
quantify local volume change from the Jacobian or divergence of these
fields~\cite{chung2001dbm}. These analyses treat deformation as the primary
measurement of change but are typically applied to group comparisons with
explicit statistical models rather than to supervised change decisions for
individual image pairs.

Registration can also serve
as an auxiliary learning task for longitudinal analysis. Denner
\emph{et al.} incorporated self-supervised deformable registration between
two time points into multi-task learning to exploit spatiotemporal changes
for multiple sclerosis lesion segmentation~\cite{denner2020spatiotemporal}.
These approaches provide a basis for using spatial correspondence in
downstream disease analysis.

In retinal OCT, registration has been used to compensate for acquisition
differences and support longitudinal measurements~\cite{pan2023retinaloctreg}.
However, pathological structures such as fluid may appear or disappear
between visits, leaving some regions without a counterpart. FluidRegNet
addresses this problem by introducing fluid seeds through sparse intensity
offsets in the moving image and registering them to follow-up fluid
regions. This establishes correspondence for newly appearing fluid and
describes fluid-growth-related deformation; its outputs also support
unsupervised fluid segmentation~\cite{andresen2024fluidregnet}. This design
illustrates a limitation of spatial transformation alone: deformation of
existing tissue may not fully represent newly appearing structures.

FRINR jointly estimates a deformation field and a residual image using
implicit neural representations. Deformation aligns anatomy shared
between visits, while a sparsity-constrained residual represents changes
such as new fluid and supports unsupervised pathology
detection~\cite{andresen2026frinr}. The model separates spatial alignment
from appearance changes that cannot be fully explained by deformation,
but this decomposition is constrained by the residual sparsity prior.
Local pathological-residual detection and visit-pair activity-change
classification also have different outputs: translating local changes
into a reduced, stable, or worsened label requires a corresponding
classification decision.

Deformation can also support learning representations of disease
progression. Morph-SSL transforms earlier OCT volumes into later volumes
during self-supervised pretraining and subsequently uses the learned
representations to predict future conversion to nAMD from a current
scan~\cite{chakravarty2024morphssl}. Our work connects these lines. As in
deformation-based morphometry, it treats estimated deformation as evidence
of change; as in learned change detection, it makes a supervised decision
for each image pair; and it retains paired-image appearance for changes
that deformation cannot represent. We first standardize the anatomy,
estimate deformation with a registration model trained without
activity-change labels, and then combine displacement and divergence with
paired-image appearance to classify the direction of activity change
between two observed visits across disease cohorts.

\section{Method}
\label{sec:method}

\subsection{Problem Formulation and Framework Overview}
\label{subsec:problem_setup}

Given longitudinal OCT B-scans from the same eye at two time points, we
denote the earlier scan by $F$ and the later scan by $M$. The task is to
predict the direction of disease activity change from $F$ to $M$, with
$y\in\{0,1,2\}$ denoting \textit{Reduced}, \textit{Stable}, and
\textit{Worsened}, respectively. During registration, $F$ is the fixed
image and $M$ is the moving image.

\begin{figure*}[!tp]
\centering
\includegraphics[width=\textwidth]{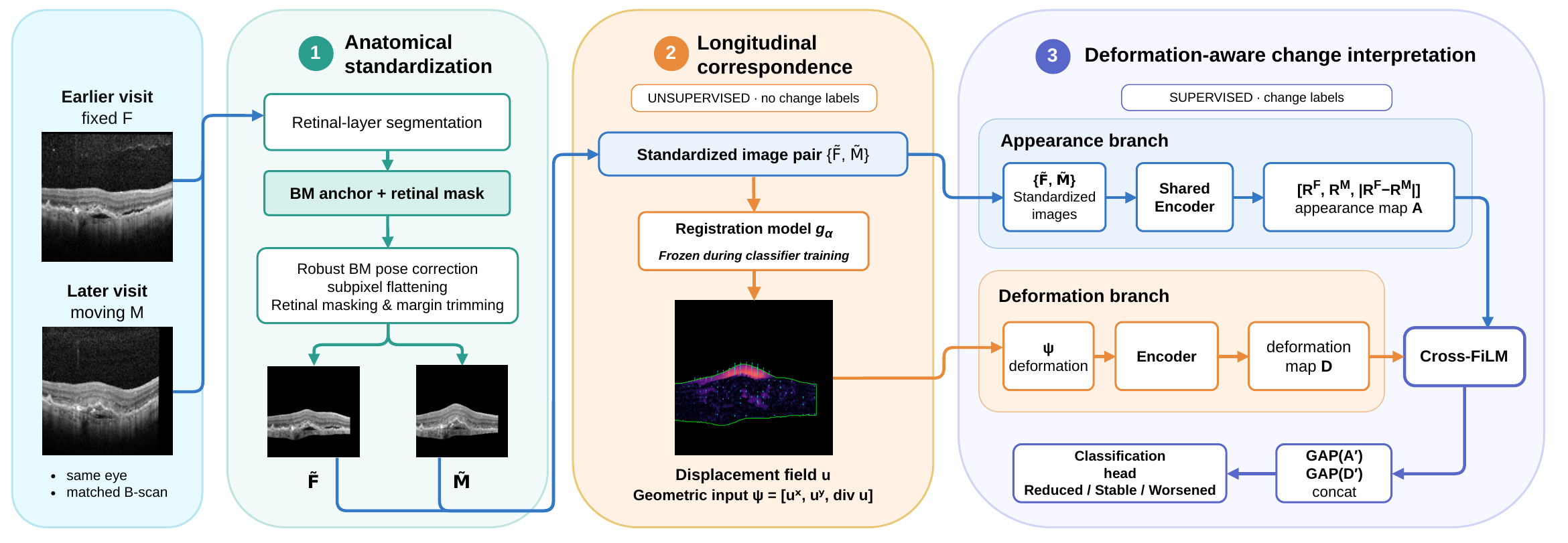}
\caption{Registration-guided framework for longitudinal OCT activity-change
classification. Earlier and later B-scans are anatomically standardized to
produce $\tilde F,\tilde M$, which enter both the registration model and the
shared appearance encoder. Registration estimates displacement $u$;
horizontal displacement, vertical displacement, and divergence form the
geometric input $\psi$. Appearance features $A$ and deformation features
$D$ undergo bidirectional spatial FiLM modulation to produce $A'$ and $D'$.
Global average pooling, concatenation, and classification yield the
Reduced, Stable, or Worsened prediction. Registration is trained without
activity-change labels and remains fixed during classifier training.}
\label{fig:pipeline}
\end{figure*}

As shown in Fig.~\ref{fig:pipeline}, the framework comprises three
modules: anatomical standardization, intervisit registration, and
deformation-aware classification. Standardization establishes a consistent
retinal orientation and geometric reference and suppresses background
signal through tissue masking and margin handling. Registration then
estimates intervisit displacement without activity-change labels. The
classifier extracts features from the standardized image pair and the
registration-derived geometry, and predicts activity change through
bidirectional feature modulation and fusion.

Standardization produces images $\tilde F,\tilde M$ and valid-region masks
$m^F,m^M$. The registration model $g_\alpha$, including velocity prediction
and integration, outputs a two-channel displacement field $u_\alpha$ on
the standardized fixed-image grid. We concatenate its horizontal
component, vertical component, and divergence along the channel dimension
to form the three-channel geometric representation $\psi_\alpha$. The
resulting data flow is
\begin{equation}
\begin{aligned}
u_\alpha&=g_\alpha(\tilde M,\tilde F),\\
\psi_\alpha&=[u_\alpha^x,u_\alpha^y,\operatorname{div}u_\alpha],\\
z&=f_\beta(\tilde F,\tilde M,\psi_\alpha),\\
\hat y&=\arg\max_{k\in\{0,1,2\}}z_k.
\end{aligned}
\label{eq:framework_mapping}
\end{equation}
Here, $\alpha$ and $\beta$ are the registration and classifier parameters,
$z$ contains the fused classification logits, and $\hat y$ is the predicted
class. The displacement $u$ describes sampling offsets, the coordinate
transformation $\phi$ resamples the image, and $\psi$ is the geometric
input to the classifier.

The appearance branch receives the standardized pair $\tilde F,\tilde M$,
while the deformation branch receives $\psi$. The nonrigidly warped moving
image is used for registration training and evaluation. Registration and
classification are trained in two stages, as described in
Sec.~\ref{subsec:training_strategy}.

\subsection{Anatomical Standardization}
\label{subsec:preprocessing}

\begin{figure*}[!t]
\centering
\includegraphics[width=\textwidth]{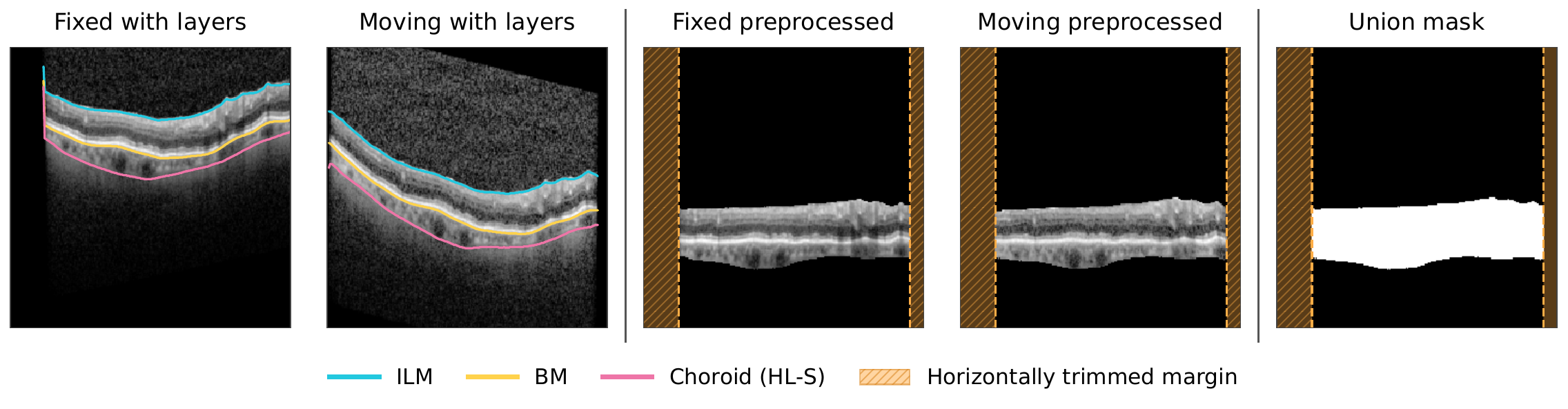}
\caption{Segmentation-guided anatomical standardization. The first two
columns show fixed and moving B-scans with predicted internal limiting
membrane (ILM), Bruch's membrane (BM), and choroid--sclera (HL-S)
boundaries. In this example, ILM and HL-S bound the tissue mask, while BM
provides the reference for pose correction and flattening. The third and
fourth columns show standardized images after geometric correction,
masking, and lateral margin handling. The final column shows the union of
the two valid tissue masks used for registration losses. Orange shading
marks lateral margins set to zero; the retained lateral interval is the
intersection of the two scans' valid intervals. Margin handling preserves
the image canvas without enlarging the retained region.}
\label{fig:preprocessing_visualization}
\end{figure*}

Anatomical standardization uses predicted retinal boundaries to establish
a consistent orientation and geometric reference and define valid tissue
regions (Fig.~\ref{fig:preprocessing_visualization}). Left-eye scans are
first flipped horizontally to standardize nasal--temporal orientation.
A robust line fit to Bruch's membrane (BM) determines image rotation and
translation to a fixed reference depth. Column-wise shifts then flatten
the remaining BM curvature~\cite{pan2023retinaloctreg}. Segmentation and
geometric correction are performed separately for each visit at native
resolution before resizing to the network input dimensions.

Valid-region masks suppress signal outside the supported tissue. Lateral
handling retains the intersection of the two scans' valid horizontal
intervals, while vertical handling uses each scan's own valid interval.
Excluded pixels are set to zero on the existing image canvas. Coordinates
within the retained region are unchanged, and that region is not enlarged
to fill the image.

Only the determination of the shared lateral interval jointly uses the
two visits; standardization does not use activity-change labels. The
standardized masks also define the registration loss region. The
segmentation model, cohort-specific mask boundaries, and numerical
parameters are specified in Sec.~\ref{subsec:implementation_details}.

\subsection{Registration Model}
\label{subsec:registration_model}

The registration model combines a VoxelMorph-style convolutional network
with velocity-field integration~\cite{balakrishnan2019voxelmorph,dalca2019diffeomorphic}
(Fig.~\ref{fig:pipeline}). The standardized moving and fixed
images are concatenated along the channel dimension and passed to a 2D
U-Net~\cite{ronneberger2015unet}, which predicts a two-channel stationary
velocity field $v$ in pixel units. Scaling-and-squaring integration
produces displacement $u$~\cite{dalca2019diffeomorphic}. We omit the
parameter subscript $\alpha$ below for clarity.

For a location $p$ on the standardized fixed-image grid, the sampling
transformation and warped moving image are
\begin{equation}
\phi(p)=p+u(p),\qquad \tilde M^\phi(p)=\tilde M(\phi(p)).
\end{equation}
Bilinear spatial sampling is used, so $\phi$ maps fixed-grid locations to
sampling locations in the moving image.

Training combines image similarity and deformation regularization. We
adopt local correlation and first-order smoothness from
VoxelMorph~\cite{balakrishnan2019voxelmorph}, together with bending
energy~\cite{rueckert1999ffd} and a negative-Jacobian
penalty~\cite{kuang2019faim}. An $L_1$ difference between Sobel edge
responses additionally encourages local edge alignment. The total
objective is
\begin{equation}
\begin{aligned}
\mathcal L_{\mathrm{reg}}={}&\lambda_{\mathrm{img}}\mathcal L_{\mathrm{img}}
+\lambda_{\mathrm{edge}}\mathcal L_{\mathrm{edge}}
+\lambda_{\mathrm{smooth}}\mathcal L_{\mathrm{smooth}}\\
&+\lambda_{\mathrm{bend}}\mathcal L_{\mathrm{bend}}
+\lambda_{\mathrm{jac}}\mathcal L_{\mathrm{jac}},
\end{aligned}
\end{equation}
where each $\lambda$ weights its corresponding term. We combine and apply
these losses within the 2D retinal support.

The loss region is the union of the standardized valid-region masks,
\begin{equation}
\Omega=\{p\mid m^F(p)>0\ \text{or}\ m^M(p)>0\}.
\end{equation}
Both masks are defined on the standardized grid before nonrigid warping;
the masks and their union remain fixed during registration optimization.

The image term $\mathcal L_{\mathrm{img}}$ is negative local normalized
cross-correlation. Each window uses squared correlation and is weighted
by the fraction of its pixels belonging to $\Omega$. Windows containing
more valid tissue thus contribute more to the objective, while retaining
intensity context from the complete window~\cite{balakrishnan2019voxelmorph}.
The edge term averages the $L_1$ differences between horizontal and
vertical Sobel responses of the fixed and warped moving images over
$\Omega$.

First-order smoothness constrains displacement variation between
neighboring locations~\cite{balakrishnan2019voxelmorph}; bending energy
constrains second-order spatial variation~\cite{rueckert1999ffd}; and the
folding penalty penalizes negative Jacobian determinants of the sampling
transformation~\cite{kuang2019faim}. These regularizers are restricted to
the valid region to constrain spatial regularity. Loss weights, window
sizes, and numerical implementation are given in
Sec.~\ref{subsec:implementation_details}.

The estimated displacement also supplies the classifier's geometric
input. The warped moving image is used to compute the registration
objective and evaluate alignment, while the classifier's appearance
input remains the standardized image pair.

\subsection{Deformation-Aware Change Classifier}
\label{subsec:evolution_classifier}

\begin{figure*}[!t]
\centering
\includegraphics[width=\textwidth]{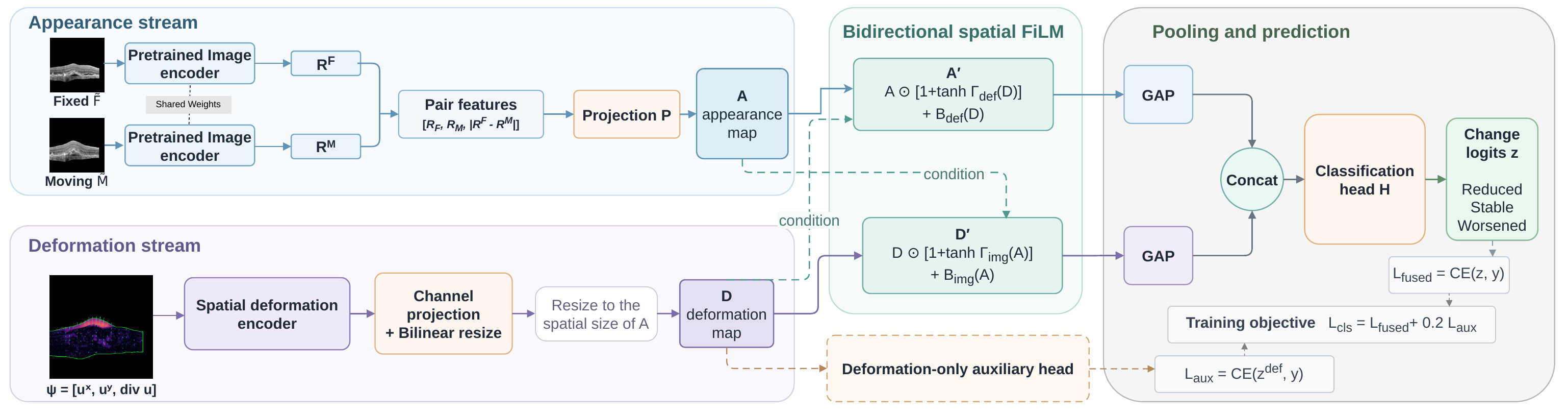}
\caption{Deformation-aware change classifier. A shared image encoder maps
standardized images $\tilde F,\tilde M$ to $R_F,R_M$. Their concatenation
with the absolute feature difference is projected by $P$ to appearance
features $A$. The three-channel geometric input $\psi$ is encoded,
channel-projected, and bilinearly resized to the spatial resolution of
$A$, producing deformation features $D$. Bidirectional spatial FiLM uses
each branch to generate scale and bias maps for the other, yielding
$A',D'$. Global average pooling, concatenation, and head $H$ produce fused
logits $z$. An auxiliary head predicts $z_{\mathrm{def}}$ from unmodulated
$D$. Both outputs receive cross-entropy supervision during training;
only the fused output is used at inference.}
\label{fig:evolution_classifier}
\end{figure*}

The classifier contains appearance and deformation branches
(Fig.~\ref{fig:evolution_classifier}). The former learns longitudinal
appearance features from the standardized image pair, and the latter
learns geometric features from displacement and divergence. Bidirectional
spatial modulation exchanges information between the branches before
joint activity-change prediction.

All three channels of $\psi$ are defined on the standardized fixed-image
grid. Divergence is computed through finite differences in pixel
coordinates. Displacement derivatives and transformation Jacobians have
been used in deformation-based morphometry to describe local geometric
change~\cite{chung2001dbm}. Here, divergence provides an additional
geometric channel describing local spatial variation in the estimated
field.

A shared image encoder $E_{\mathrm{img}}$ extracts features from the two
visits,
\begin{equation}
R_F=E_{\mathrm{img}}(\tilde F),\qquad
R_M=E_{\mathrm{img}}(\tilde M).
\end{equation}
The features and their element-wise absolute difference are concatenated
and projected to the appearance feature map,
\begin{equation}
A=P([R_F,R_M,|R_F-R_M|]),
\end{equation}
where brackets denote channel concatenation and $P$ is learnable. This
representation retains the individual appearances and their differences.

The deformation encoder extracts features from $\psi$ and projects their
channels. Its output is bilinearly resized to the spatial resolution of
$A$, producing deformation features $D$. For the $224\times224$ input
configuration used here, the $28\times28$ deformation feature map is
resized to the appearance branch's $7\times7$ grid; both maps have 256
channels. This matches the feature dimensions for spatial modulation.

We use bidirectional spatial modulation based on FiLM~\cite{perez2018film}.
Each branch predicts scale and bias maps to modulate the other branch:
\begin{equation}
\begin{aligned}
A'&=A\odot[1+\tanh(\Gamma_{\mathrm{def}}(D))]+B_{\mathrm{def}}(D),\\
D'&=D\odot[1+\tanh(\Gamma_{\mathrm{img}}(A))]+B_{\mathrm{img}}(A).
\end{aligned}
\end{equation}
Here, $\odot$ denotes element-wise multiplication. The maps are generated
by learnable $1\times1$ convolutions and match the receiving features in
spatial dimensions and channel count. Both modulation directions are
computed from the unmodulated maps $A,D$.

The modulated features are globally average-pooled (GAP), concatenated,
and passed to the fused classification head $H$:
\begin{equation}
h=[\operatorname{GAP}(A'),\operatorname{GAP}(D')],\qquad z=H(h).
\end{equation}
An auxiliary head operates on the unmodulated deformation features to
encourage that branch to retain activity-related information:
\begin{equation}
z_{\mathrm{def}}=H_{\mathrm{def}}(\operatorname{GAP}(D)).
\end{equation}
The auxiliary head is used only during training. Inference uses the fused
logits $z$.

\subsection{Two-Stage Training Strategy}
\label{subsec:training_strategy}

Registration and classification are optimized separately. In the first
stage, registration is trained only on training-set image pairs, without
activity-change labels:
\begin{equation}
\alpha^\star=\arg\min_\alpha\,
\mathbb E_{\mathcal D_{\mathrm{train}}}
\left[\mathcal L_{\mathrm{reg}}
(\alpha;\tilde F,\tilde M,m^F,m^M)\right].
\label{eq:registration_training}
\end{equation}
Here, $\mathcal D_{\mathrm{train}}$ denotes the training set and
$\alpha^\star$ the learned registration parameters. In the second stage,
these parameters are fixed and the classifier is trained using the
resulting geometric inputs:
\begin{equation}
\beta^\star=\arg\min_\beta\,
\mathbb E_{\mathcal D_{\mathrm{train}}}
\left[\mathcal L_{\mathrm{cls}}
(\beta;\tilde F,\tilde M,\psi_{\alpha^\star},y)\right].
\label{eq:classification_training}
\end{equation}
The classification objective combines cross-entropy for the fused and
auxiliary predictions:
\begin{equation}
\mathcal L_{\mathrm{cls}}=\operatorname{CE}(z,y)
+\lambda_{\mathrm{aux}}\operatorname{CE}(z_{\mathrm{def}},y),
\end{equation}
with $\lambda_{\mathrm{aux}}=0.2$. Auxiliary supervision acts on the
deformation representation before appearance-conditioned modulation,
encouraging geometric features relevant to the classification target.

During classifier training, the appearance encoder, deformation encoder,
modulation modules, and classification heads are updated jointly. The
registration model remains fixed, and classification gradients do not
propagate to its parameters. At inference, image pairs pass through
standardization, the fixed registration model, and the trained classifier;
the activity-change label is determined by the largest fused logit.

\section{Data}
\label{sec:experiments}

We used three longitudinal OCT cohorts. MARIO provided training,
validation, and internal testing data. OLIVES and CSC were used for
external validation of the models trained on MARIO.
All cohorts define three directional change classes, but their reference
labels have distinct definitions based on expert grading, biomarker
transitions, or changes in segmented fluid area.

\subsection{MARIO -- nAMD Treatment Monitoring}
\label{subsec:dataset}

We used the public MARIO Task~1 dataset~\cite{quellec2025mario_dataset},
focusing on its main patient cohort from Brest,
France~\cite{zeghlache2025mario}. The cohort includes 136 patients with
nAMD receiving anti-VEGF treatment, with a mean of 7.10 visits per eye.
Visit intervals are variable and extend to approximately 1,600 days.

Task~1 provides pairs of 2D B-scans from consecutive visits of the same
eye. We retained the officially released image pairings and
patient-disjoint splits. Image-level change labels for the training and
validation sets were assigned by one ophthalmologist; test images were
independently annotated by two ophthalmologists~\cite{zeghlache2025mario}.

We retained the three directional classes \textit{Reduced},
\textit{Stable}, and \textit{Worsened}. We excluded 2,312 pairs labeled
\textit{Other}, comprising 2,303 uninterpretable pairs and nine pairs
labeled \textit{Appeared and Eliminated}. All compared models used the
same three-class subset.

The official training, validation, and test splits include 68, 34, and
34 patients, corresponding to 92, 50, and 47 eyes, respectively. After
excluding Other, the subset contains 27,535 B-scan pairs from 1,128
consecutive-visit OCT volume pairs. Table~\ref{tab:dataset_counts} gives
the class distribution; Stable is the majority class in all three splits.

\begin{table}[H]
\caption{Sample counts in the retained three-class MARIO subset.}
\label{tab:dataset_counts}
\centering
\small
\octtablefont
\setlength{\tabcolsep}{5pt}
{\renewcommand{\arraystretch}{1.08}
\begin{tabularx}{\columnwidth}{lYYYY}
\toprule
& \multicolumn{4}{c}{Retained B-scan pairs} \\
\cmidrule(lr){2-5}
Split & Total & Reduced & Stable & Worsened \\
\midrule
Train & 13,201 & 2,157 & 9,414 & 1,630 \\
Validation & 6,495 & 1,033 & 4,764 & 698 \\
Test & 7,839 & 1,090 & 5,963 & 786 \\
\midrule
Total & 27,535 & 4,280 & 20,141 & 3,114 \\
\bottomrule
\end{tabularx}}
\end{table}

\subsection{OLIVES -- DR/DME Treatment Monitoring}
\label{subsubsec:olives_dataset}

OLIVES is a public longitudinal retinal imaging dataset from the PRIME
(diabetic retinopathy) and TREX-DME (diabetic macular edema) clinical
trials~\cite{prabhushankar2022olives}. We used image-level binary biomarker
annotations from its VIP Cup 2023 public release to construct longitudinal
reference labels for external validation of the models trained on MARIO.
The annotations were taken from the release's training file,
\texttt{Training\_Biomarker\_Data.csv}.\footnote{Biomarker annotations:
\href{https://github.com/olivesgatech/VIPCUP2023_OLIVES/blob/alt-branch/csv_dir/Training_Biomarker_Data.csv}{VIP Cup 2023 annotation file}; release and split descriptions:
\href{https://github.com/olivesgatech/VIPCUP2023_OLIVES/blob/alt-branch/README.md}{official repository documentation}.}
The release's training designation describes the source partition; in
this study, these images and derived change labels were used for external
testing.

For each eye, we selected its earliest and latest biomarker-labeled visits
within the same trial and treatment arm and paired identical B-scan
indices. To evaluate macular-edema-related change, we selected B5,
representing diffuse retinal thickening or diabetic macular edema.
\textit{Reduced} denotes a B5 transition from present to absent, and
\textit{Worsened} denotes absent to present. For a conservative
\textit{Stable} reference group, all six biomarkers supplied in this
release were required to be absent at both visits. This restricted group
does not include every case with persistent but unchanged biomarkers.
Pairs satisfying none of these rules were excluded.

The resulting subset contains 1,680 B-scan pairs from 74 patients and
74 eyes: 1,583 Reduced, 21 Stable, and 76 Worsened pairs, involving 68,
five, and 14 patients, respectively. A patient's B-scans can belong to
different change classes, so the class-specific patient counts overlap.
The endpoint is B5-related longitudinal change under these label rules.

\subsection{CSC -- Longitudinal Subretinal-Fluid Change}
\label{subsubsec:csc_dataset}

This private longitudinal dataset originated from a clinical study of
acute central serous chorioretinopathy (CSC) conducted at the Department
of Ophthalmology of the Medical University of
Vienna~\cite{gerendas2018csc}. The evaluated subset contains 930 B-scan
pairs from 186 longitudinal visit pairs and 44 patients, using five central
B-scans per visit pair.

Reference labels were derived from changes in segmented subretinal-fluid
(SRF) area. We counted SRF pixels on the original segmentation grid and
denoted the later-minus-earlier area difference by $\Delta\mathrm{SRF}$.
A pair was labeled \textit{Reduced} when $\Delta\mathrm{SRF}<-T$,
\textit{Stable} when $|\Delta\mathrm{SRF}|\leq T$, and
\textit{Worsened} when $\Delta\mathrm{SRF}>T$. We selected $T=100$ from
candidate thresholds of 75, 100, and 150 based on the resulting class
balance. The threshold is expressed in area pixel counts on the original
segmentation grid. The subset contains 471 Reduced, 237 Stable, and
222 Worsened pairs.

Although the three cohorts share the same category names, each retains
its own reference-label definition.

\section{Experiments}

We first compared classification performance on MARIO under a common
training and evaluation protocol and then performed external validation on
OLIVES and CSC. An ablation study assessed the contribution of individual components of the proposed method. Retinal-layer segmentation was used to quantify anatomical agreement before and after registration, and visualizations qualitatively examined spatial relationships between estimated deformation and the underlying lesion change.

\subsection{Change Classification on MARIO}
\label{subsec:mario_protocol}
\label{subsubsec:baseline_protocol}

We compared the proposed method on the MARIO test split with five
image-based baselines with publicly available implementations and
pretrained initialization weights: scyyd4~\cite{ding2025mario},
Lumine~\cite{hao2025mario}, DF41~\cite{zhang2025mario},
Optima~\cite{emre2025mario}, and STEP~\cite{beltran2025mario}.
The models were implemented from definitions released by the original
teams.\footnote{Source repositories:
\href{https://github.com/YIDING4869/MARIO2024}{scyyd4},
\href{https://github.com/lumine-1/MARIO_Project}{Lumine},
\href{https://github.com/pzhangwj/mario_challenge_code}{DF41},
\href{https://github.com/EmreTaha/Siamese-EMD-for-AMD-Change}{Optima}, and
\href{https://github.com/BIT-UPM/mario_miccai_24_step_amd}{STEP}; accessed
July 21, 2026.}
All models used the same three-class subset, patient-disjoint splits,
anatomical standardization, input resolution, image augmentation,
optimization settings, and validation model-selection rule. Each retained
its encoder, fusion mechanism, and pretraining strategy, as detailed in
Sec.~\ref{subsec:implementation_details}.

Each classifier was trained independently with five random seeds on the
same split. Checkpoints were selected by validation macro-F1 and evaluated
on the fixed test set. The proposed registration model was trained only
on the MARIO training split without activity-change labels and remained
fixed during classifier training. Deformation-field augmentation was
applied only to the proposed deformation stream.

\subsection{External Validation on OLIVES and CSC}
\label{subsec:external_protocols}

Models trained on MARIO were directly evaluated on B5-related change in
OLIVES and SRF change in CSC. The main comparison was with Lumine, which
achieved the highest mean macro-F1 among the reproduced image baselines
in the MARIO test comparison.

Both methods used source checkpoints from their five corresponding
random seeds. The models, including the proposed registration network
and classifier, were applied without retraining, fine-tuning, or
checkpoint reselection on the external cohorts.
Preprocessing used the specified cohort-specific mask settings, shared
by both methods within each cohort. These experiments assess generalization
from nAMD activity-change classification to the other cohort-specific
change endpoints.

\subsection{Ablation Study}
\label{subsec:ablation_protocol}

We changed one component or input group at a time. All configurations were
trained on the MARIO training split using the same five seeds,
optimization settings, and validation macro-F1 checkpoint-selection rule
as the main experiment. Comparisons on the validation split were
descriptive.

The full model combines anatomical standardization, horizontal and
vertical displacement, divergence, and deformation-branch auxiliary
supervision. The ablation configurations are:
\begin{itemize}
\item \textit{Without auxiliary supervision:} omits the deformation-branch
classification loss while retaining both input streams, fusion, and the
main classification loss.
\item \textit{Without divergence:} omits the divergence channel while
retaining horizontal and vertical displacement and auxiliary supervision.
\item \textit{Zeroed geometric inputs:} replaces all displacement and
divergence inputs with zeros during training and evaluation, retaining the
appearance branch, deformation branch, fusion architecture, and auxiliary
objective.
\item \textit{Without anatomical standardization:} omits BM-based geometric
correction, tissue masking, and margin handling while retaining resizing,
intensity normalization, displacement and divergence inputs, and auxiliary
supervision. The registration model is retrained for these inputs, and its
image and field cache is used to train the five classifiers.
\end{itemize}
Zeroed geometric inputs assess the contribution of registration-derived
information with the classifier architecture retained. The configuration
without standardization assesses the joint contribution of the complete
standardization module.

\subsection{Anatomical Agreement after Registration}
\label{subsec:registration_protocol}

Because manual registration ground truth is unavailable, we compared
retinal-layer agreement before and after registration on the complete
MARIO test subset. \textit{Before registration} denotes the anatomically
standardized images before nonrigid warping; \textit{after registration} denotes the moving image resampled with the estimated transformation.

The SD-RetinaNet model provided eleven segmented layer boundaries from ILM to
BM~\cite{fazekas2026sdretinanet}. Before registration, predicted boundaries
were mapped through each scan's preprocessing transforms to the
standardized grid. After registration, the same segmentation model was
applied again to the warped moving image. The fixed segmentation served
as the reference in both conditions.

We compared layer-region overlap and boundary distances by change class. These measurements assess anatomical agreement reflected
by the segmentations and are influenced by both registration and
re-segmentation.

\subsection{Spatial Correspondence of Deformation and Lesion Change in CSC}

We qualitatively visualized longitudinal OCT B-scans, scanning laser
ophthalmoscopy (SLO) images, automated lesion-thickness change maps, and
displacement maps together to inspect spatial relationships between
estimated deformation and lesion change. SLO images were resampled to each
visit's OCT field of view, and all 49 B-scans per visit contributed to the
projections. Lesion thickness was computed from all automatically segmented
lesion categories, and displacement magnitudes were mapped to the earlier
native OCT grid and summarized by their 95th percentile over depth.

\subsection{Metrics and Statistical Analysis}

\subsubsection{Change Classification}
\label{subsec:evaluation_metrics}

We report accuracy, macro-F1, mean one-versus-rest specificity, and multiclass
Matthews correlation coefficient (MCC, denoted $R_K$ in MARIO)
\cite{sokolova2009measures,gorodkin2004rk,zeghlache2025mario}.
Macro-F1 is the primary metric because of class imbalance
\cite{he2009imbalanced}. Metrics are pooled over all evaluated pairs and
summarized as mean $\pm$ sample SD across five runs. Undefined F1 and MCC
values are assigned zero. Error analysis uses row-normalized confusion
matrices. For a threshold-free CSC analysis, we also compute Spearman correlation
between continuous SRF change and the ordinal score
$q=p(\textit{Worsened})-p(\textit{Reduced})$, summarized across runs.

\subsubsection{Registration}
\label{subsubsec:registration_metrics}

Layer Dice is averaged over the ten regions between ILM and BM, excluding
background. Boundary average symmetric distance (ASD) is averaged over the
ten boundaries other than BM; because BM anchors flattening, it is
analyzed separately, and ASD below refers to these ten boundaries.
Distances use complete in-image contours sampled at intervals
of at most 0.5 pixels in arc length, in $224\times224$ model-grid pixels.
A region present in only one segmentation receives zero Dice; no region was
empty in both segmentations. For each B-scan pair, we compute the change
$\Delta=\text{After}-\text{Before}$, so that positive $\Delta$Dice and
negative $\Delta$ASD indicate improved agreement. We report mean $\pm$
sample SD of $\Delta$ across pairs for each class.

\subsubsection{Statistical Analysis}
\label{subsec:statistical_analysis}

For each classification metric, we tested whether Proposed outperformed the
strongest baseline, Lumine, using paired patient-level bootstrap resampling
\cite{field2007cluster}. For each method, class probabilities were averaged
across the five seeds for each B-scan pair, and the class with the highest
mean probability defined the ensemble prediction. Each of 100,000 replicates
sampled patients with replacement, retaining all their B-scan pairs with
multiplicity and using identical patient draws for both methods. Metrics were
recomputed over the sampled pairs, and the Proposed-minus-Lumine difference
was recorded. The one-sided bootstrap $p$-value was estimated as the fraction
of differences less than or equal to zero, with a significance threshold of
0.05. Tables report mean $\pm$ sample SD across individual runs; stars denote
the corresponding ensemble comparisons.

For the CSC correlation comparison, 20,000 paired crossed-bootstrap
replicates resampled both seeds and patients with replacement
\cite{field2007cluster}, retaining all pairs of each sampled patient with
multiplicity and using identical draws for both methods. The 2.5th and
97.5th percentiles of the seed-averaged correlation differences define the
95\% confidence interval. This secondary analysis was separate from the
classification tests.

For registration, we tested whether the mean per-pair change differed from
zero within each class using two-sided paired patient-level bootstrap
resampling with 100,000 replicates, in which patients were sampled with
replacement and all their B-scan pairs were retained with multiplicity.
The same draws were used to compare the mean change of each changed class
with that of Stable pairs. Ablation comparisons are descriptive.

\begin{table*}[!t]
\caption{MARIO test results under the common retraining protocol.
Values are mean $\pm$ SD across five runs. Best values are in bold and
second-best values are underlined.}
\label{tab:main_results}
\centering
\small
\octtablefont
\setlength{\tabcolsep}{6pt}
{\renewcommand{\arraystretch}{1.08}
\begin{tabularx}{\textwidth}{lYYYY}
\toprule
& \multicolumn{4}{c}{MARIO test subset} \\
\cmidrule(lr){2-5}
Method & Acc. & MCC & Mean spec. & Macro-F1 \\
\midrule
scyyd4~\cite{ding2025mario} & 0.893\textpm0.010 & 0.722\textpm0.021 & 0.903\textpm0.006 & 0.814\textpm0.012 \\
Lumine~\cite{hao2025mario} & \tblsecond{0.903\textpm0.006} & \tblsecond{0.750\textpm0.011} & \tblsecond{0.915\textpm0.003} & \tblsecond{0.831\textpm0.009} \\
DF41~\cite{zhang2025mario} & 0.875\textpm0.004 & 0.679\textpm0.006 & 0.896\textpm0.002 & 0.771\textpm0.004 \\
Optima~\cite{emre2025mario} & 0.888\textpm0.004 & 0.713\textpm0.006 & 0.905\textpm0.004 & 0.804\textpm0.007 \\
STEP~\cite{beltran2025mario} & 0.893\textpm0.007 & 0.723\textpm0.013 & 0.905\textpm0.007 & 0.812\textpm0.009 \\
\midrule
Proposed & \tblbest{0.918\textpm0.002}\tblsig{***} & \tblbest{0.788\textpm0.003}\tblsig{**} & \tblbest{0.926\textpm0.005}\tblsig{*} & \tblbest{0.856\textpm0.002}\tblsig{**} \\
\bottomrule
\end{tabularx}}
\tblsignificancenote
\end{table*}

\subsection{Implementation Details}
\label{subsec:implementation_details}


\subsubsection{Anatomical Standardization}

We used a 41-column window to smooth the BM anchor and excluded 5\% of columns
at each lateral end when fitting the robust reference line. Layer boundaries were predicted by a pretrained external SD-RetinaNet
checkpoint~\cite{fazekas2026sdretinanet}, trained on an independent dataset
and kept fixed throughout the pipeline. MARIO and OLIVES used the predicted
ILM and choroid--sclera (HL-S) boundaries as the upper and lower mask limits,
respectively.
CSC instead used ILM as the upper limit and BM plus 64 pixels at native
image resolution as the lower limit, as the choroid boundary was not reliably segmented.
Both compared models used the same preprocessing within each cohort.
A full-image mask is the configured fallback
if a retinal mask cannot be constructed; a valid BM anchor is still required
for flattening.

\subsubsection{Registration and Classification}

All B-scans were resized to $224\times224$. The registration U-Net used
encoder widths $(16,32,64,64,128)$; velocity was scaled by 0.2 and
integrated with seven scaling-and-squaring steps. LNCC used a $5\times5$
window, and the loss weights were $\lambda_{\mathrm{img}}=3.0$,
$\lambda_{\mathrm{edge}}=0.6$,
$\lambda_{\mathrm{smooth}}=\lambda_{\mathrm{bend}}=0.01$, and
$\lambda_{\mathrm{jac}}=1000$. Registration was trained with
Adam~\cite{kingma2015adam} for 500 epochs (learning rate $10^{-4}$, batch
size 16). The classifier used an ImageNet-pretrained ConvNeXt-Large
appearance encoder~\cite{deng2009imagenet,liu2022convnext} projected to 256
channels, a three-stage residual deformation encoder with widths
$(64,128,256)$, and zero-initialized Cross-FiLM fusion. It was trained with
AdamW~\cite{loshchilov2019adamw} for 20 epochs (learning rate $10^{-4}$,
decayed by 0.8 every two epochs; weight decay $10^{-4}$; batch size 16)
using unweighted cross-entropy and $\lambda_{\mathrm{aux}}=0.2$.
Deformation-field augmentation used branch dropout 0.1, displacement-scale
jitter 0.05, and Gaussian displacement noise with a standard deviation of
0.25 pixels. Checkpoints were selected by validation macro-F1. For
registration evaluation, the warped image was re-segmented with the five
SD-RetinaNet fold models at $512\times512$, and the predicted boundaries
were mapped back to the $224\times224$ grid. All experiments were performed
on an NVIDIA RTX A6000 GPU.

\subsubsection{Baseline Models}

All baselines and the proposed method used the same cleaned MARIO dataset,
preprocessing cache, patient-disjoint splits, $224\times224$ resolution, image
augmentation, optimization settings, and validation macro-F1 model-selection
rule. 
We retained each model's encoder, fusion mechanism, and reported pretraining
strategy: ImageNet initialization for scyyd4, Lumine, and DF41, a
biomarker-pretrained Swin checkpoint~\cite{liu2021swin} for Optima, and an
OCT-pretrained RETFound checkpoint~\cite{zhou2023retfound} for STEP. Here,
Optima denotes the Swin component of Emre \textit{et al.}'s submission,
pretrained for biomarker detection on OLIVES~\cite{emre2025mario}; we evaluated
this component individually under the common protocol. The output layer was
adapted to the three retained classes, with channel replication and
normalization applied where required by the input interface.

\begin{table*}[!t]
\caption{External validation of MARIO-trained models on CSC (SRF-based
labels; 930 B-scan pairs, 44 patients) and OLIVES (B5-based labels; 1,680
B-scan pairs, 74 patients) without retraining or fine-tuning. Values are mean
$\pm$ SD across five runs. Within each cohort, the better value is in bold.}
\label{tab:external_transfer}
\centering
\small
\octtablefont
\setlength{\tabcolsep}{6pt}
{\renewcommand{\arraystretch}{1.45}
\begin{tabularx}{\textwidth}{clYYYY}
\toprule
& Method & Acc. & MCC & Mean spec. & Macro-F1 \\
\midrule
\addlinespace[2pt]
\multirow{2}{*}{\rotatebox[origin=c]{90}{\footnotesize\textbf{CSC}}}
& Lumine~\cite{hao2025mario} & 0.707\textpm0.030 & 0.545\textpm0.034 & 0.852\textpm0.010 & 0.663\textpm0.025 \\
& Proposed & \tblbest{0.770\textpm0.012}\tblsig{***} & \tblbest{0.637\textpm0.015}\tblsig{***} & \tblbest{0.880\textpm0.005}\tblsig{***} & \tblbest{0.730\textpm0.015}\tblsig{***} \\
\addlinespace[2pt]
\midrule[\heavyrulewidth]
\addlinespace[2pt]
\multirow{2}{*}{\rotatebox[origin=c]{90}{\footnotesize\textbf{OLIVES}}}
& Lumine~\cite{hao2025mario} & 0.809\textpm0.064 & 0.400\textpm0.090 & 0.921\textpm0.018 & 0.566\textpm0.057 \\
& Proposed & \tblbest{0.895\textpm0.021}\tblsig{***} & \tblbest{0.515\textpm0.042}\tblsig{***} & \tblbest{0.944\textpm0.008}\tblsig{*} & \tblbest{0.631\textpm0.017}\tblsig{***} \\
\addlinespace[2pt]
\bottomrule
\end{tabularx}}
\tblsignificancenote
\end{table*}

\begin{table*}[!t]
\caption{MARIO validation ablations (mean $\pm$ SD across five runs).
Std.: anatomical standardization; Def.: displacement; Div.: divergence;
Aux.: auxiliary loss for the deformation branch. Disabled deformation inputs are zeroed while retaining
the branch and fusion architecture. Best values are in bold.}
\label{tab:ablation_results}
\centering
\footnotesize
\octtablefont
\setlength{\tabcolsep}{3.5pt}
{\renewcommand{\arraystretch}{1.10}
\begin{tabularx}{\textwidth}{ccccYYYY}
\toprule
\multicolumn{4}{c}{Components} & \multicolumn{4}{c}{MARIO validation subset} \\
\cmidrule(lr){1-4} \cmidrule(lr){5-8}
Std. & Def. & Div. & Aux. & Acc. & MCC & Mean spec. & Macro-F1 \\
\midrule
\tblcheck & \tblcheck & \tblcheck & \tblcheck & \tblbest{0.905\textpm0.002} & \tblbest{0.769\textpm0.004} & \tblbest{0.914\textpm0.004} & \tblbest{0.838\textpm0.004} \\
\tblcheck & \tblcheck & \tblcheck & \tblcross & 0.903\textpm0.003 & 0.764\textpm0.005 & 0.913\textpm0.003 & 0.836\textpm0.003 \\
\tblcheck & \tblcheck & \tblcross & \tblcheck & 0.902\textpm0.001 & 0.762\textpm0.002 & 0.911\textpm0.006 & 0.832\textpm0.003 \\
\tblcheck & \tblcross & \tblcross & \tblcheck & 0.898\textpm0.004 & 0.752\textpm0.012 & 0.907\textpm0.009 & 0.825\textpm0.009 \\
\tblcross & \tblcheck & \tblcheck & \tblcheck & 0.893\textpm0.002 & 0.737\textpm0.004 & 0.900\textpm0.007 & 0.814\textpm0.002 \\
\bottomrule
\end{tabularx}}
\end{table*}

\section{Results}
\label{sec:results}

\subsection{Change Classification}
\label{subsec:sota_comparison}

\begin{figure}[!t]
\centering
\includegraphics[width=\linewidth]{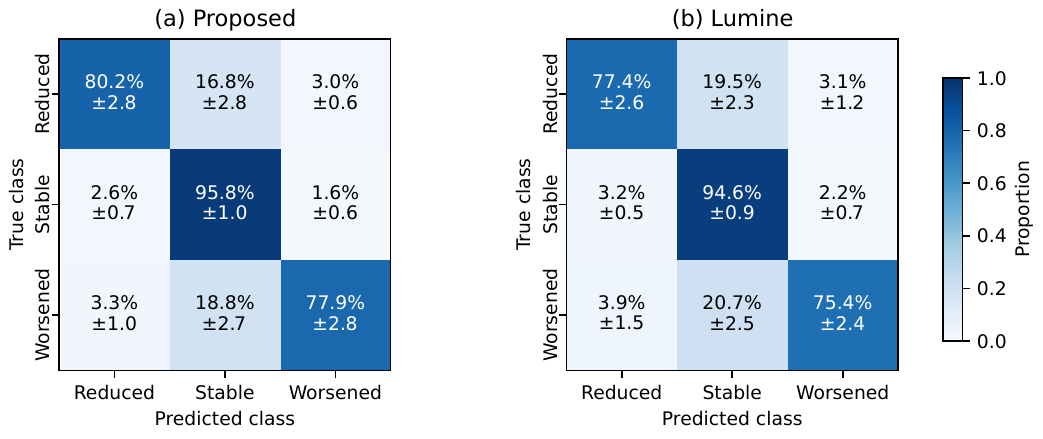}
\caption{MARIO row-normalized confusion matrices for Proposed (a) and
Lumine (b). Entries show mean $\pm$ sample SD across five runs, in percentage
points. Both methods use identical display scales.}
\label{fig:error_analysis}
\end{figure}

Table~\ref{tab:main_results} shows the performance of the different compared methods on MARIO.
The highest mean performance
on all four metrics is achieved by our Proposed model. Macro-F1 reached $0.856\pm0.002$, compared with
$0.831\pm0.009$ for Lumine, the strongest reproduced baseline.
One-sided patient-bootstrap comparisons of the probability-averaged ensembles
favored Proposed on all four metrics ($p<0.05$).
The confusion matrices in Fig.~\ref{fig:error_analysis}(a,b) show higher
recall for Proposed in all three classes. Reduced and Worsened recall
increased from $77.4\%$ to $80.2\%$ and from $75.4\%$ to $77.9\%$,
respectively, while Stable recall increased from $94.6\%$ to $95.8\%$.
Both methods most often misclassified Reduced or Worsened pairs as Stable.

Table~\ref{tab:external_transfer} reports the external validation of
the MARIO-trained models on CSC and OLIVES without adaptation.
On CSC, Proposed achieved higher values for all four metrics, with macro-F1
increasing from $0.663\pm0.025$ to $0.730\pm0.015$
(Table~\ref{tab:external_transfer}). The probability-averaged ensemble
comparisons favored Proposed on all four metrics ($p<0.001$). Its ordinal
score also correlated more
strongly with continuous SRF change: $0.797\pm0.020$ versus
$0.742\pm0.016$, with a paired difference of $0.054$ (95\% CI,
$0.004$--$0.108$).

On OLIVES, Proposed also achieved higher mean values for all metrics, with
macro-F1 of $0.631\pm0.017$ versus $0.566\pm0.057$ for Lumine
(Table~\ref{tab:external_transfer}). As for CSC, the probability-averaged ensemble
comparisons on all four metrics also favored Proposed ($p<0.05$). 





\subsection{Ablation Study}
\label{subsec:ablation_study}

The full model achieved the highest mean values on all four validation
metrics (Table~\ref{tab:ablation_results}). Relative to its macro-F1 of
$0.838\pm0.004$, removing auxiliary supervision or divergence reduced
macro-F1 by $0.002$ and $0.006$, respectively. Zeroing the deformation inputs
caused a larger reduction of $0.013$, while removing anatomical standardization
produced the largest decrease ($0.024$). These descriptive comparisons
show gains from geometric inputs and anatomical standardization in models
that retain the appearance branch; the auxiliary loss provides a small
numerical benefit.

\subsection{Registration Evaluation}
\label{subsec:registration_evaluation}


Table~\ref{tab:layer_registration} summarizes the change in layer
agreement produced by registration on the MARIO test split, measured after
re-segmentation of the warped image. For Reduced and Worsened pairs,
registration increased Dice by $0.081$ and $0.121$ and reduced ASD by
$1.036$ and $1.589$ pixels, respectively (all $p<0.001$). Stable pairs,
which were already closely aligned before registration (Dice $0.814$, ASD
$0.641$ pixels), showed only a small ASD reduction ($0.063$ pixels,
$p=0.033$) and no significant Dice change ($-0.013$, $p=0.145$).
Consequently, the change produced by registration was substantially larger
for changed pairs than for Stable pairs: relative to Stable, $\Delta$Dice
was higher by $0.094$ for Reduced and $0.134$ for Worsened pairs, and
$\Delta$ASD was lower by $0.973$ and $1.526$ pixels (all $p<0.001$).
Registration thus improved anatomical agreement, and the improvement was
much larger for pairs with activity change, indicating that a larger part
of the estimated deformation in these pairs reflects anatomical change
rather than residual misalignment.\footnote{BM ASD increased by
$1.224\pm2.139$ pixels after registration because BM is the boundary
fixed by flattening before registration.}
The scores reflect agreement with automated segmentations after the
combined registration and re-segmentation procedure.

\begin{table}[!t]
\caption{Change in MARIO retinal-layer agreement produced by registration
($\Delta=\text{After}-\text{Before}$, mean $\pm$ SD across B-scan pairs;
After denotes re-segmentation of the warped moving image). Dice averages ten
layer regions; ASD averages ten boundaries in model pixels. Pairs come from
33, 34, and 31 patients, respectively. $p$: two-sided paired patient-level
bootstrap test of mean $\Delta=0$, i.e., After versus Before.}
\label{tab:layer_registration}
\centering\footnotesize\octtablefont
\setlength{\tabcolsep}{2pt}
{\renewcommand{\arraystretch}{1.12}
\begin{tabular*}{\columnwidth}{@{\extracolsep{\fill}}lrcccc}
\toprule
& & \multicolumn{2}{c}{Layer Dice} & \multicolumn{2}{c}{Boundary ASD} \\
\cmidrule(lr){3-4}\cmidrule(lr){5-6}
Class & Pairs & $\mathsf{\Delta}$Dice $\uparrow$ & $p$ & $\mathsf{\Delta}$ASD $\downarrow$ & $p$ \\
\midrule
Reduced & 1,090 & +0.081\textpm0.102 & $<$0.001 & $-$1.036\textpm1.166 & $<$0.001 \\
Stable & 5,963 & $-$0.013\textpm0.084 & 0.145 & $-$0.063\textpm0.384 & 0.033 \\
Worsened & 786 & +0.121\textpm0.125 & $<$0.001 & $-$1.589\textpm2.777 & $<$0.001 \\
\bottomrule
\end{tabular*}}
\end{table}

\subsection{Spatial Localization in the CSC Cohort}
\label{subsubsec:csc_spatial_localization}
\begin{figure*}[!p]
\centering
\includegraphics[width=\textwidth]{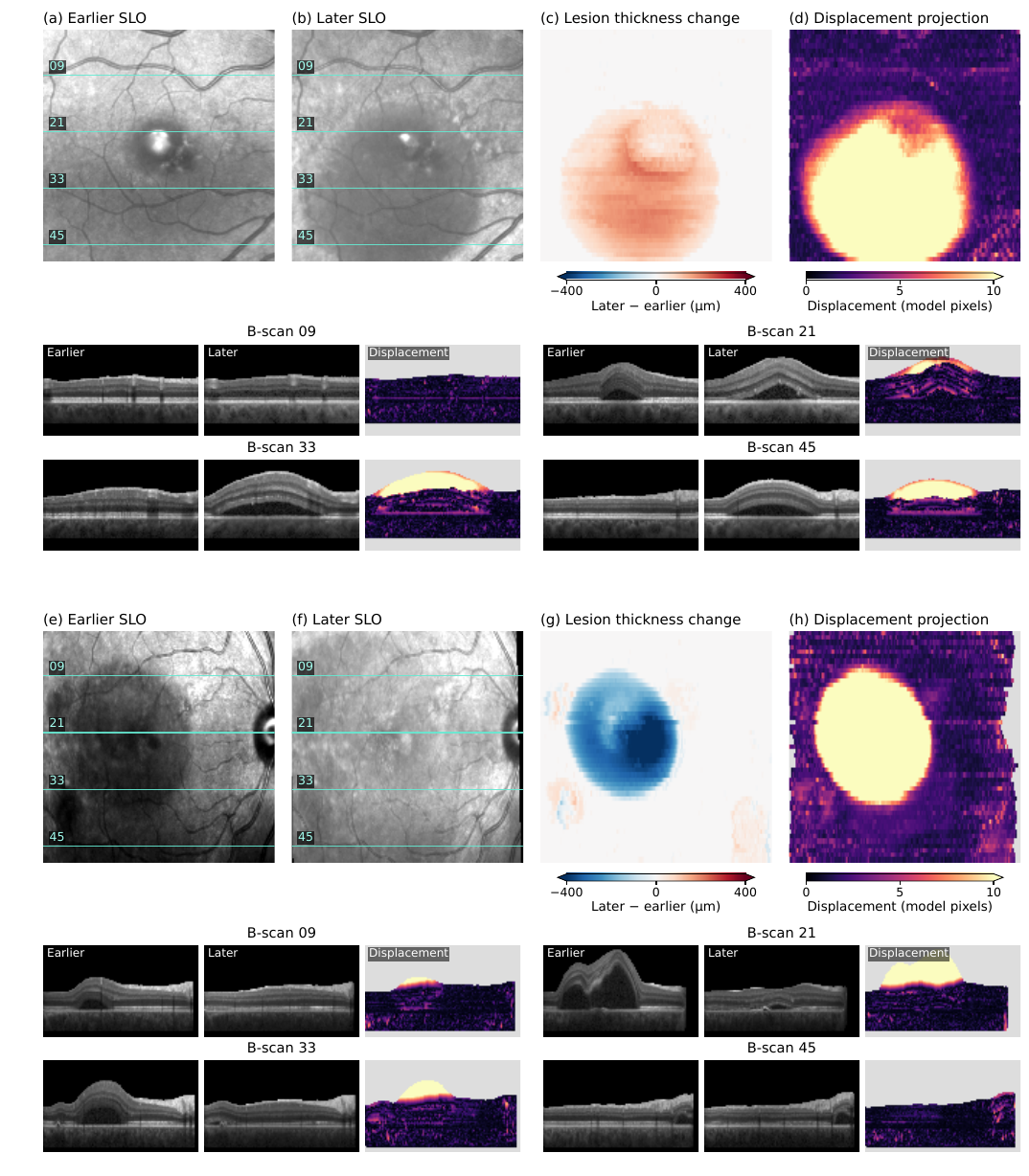}
\caption{CSC spatial visualization for two visit pairs separated by 42 days:
(a--d) an SRF increase and (e--h) an SRF decrease. (a,b,e,f) Earlier and
later SLO images restricted to the recorded OCT scan footprints; four scan
locations (cyan lines) link the SLO views to the earlier and later B-scans
and their displacement maps shown below each case. (c,g) Later minus earlier
automated lesion thickness from all 49 scans at corresponding scan/lateral
indices in each visit's native acquisition grid, in $\mu$m (values beyond
$\pm400$ clipped). (d,h) Depth-wise 95th-percentile displacement projection.
Displacement is in model pixels (0--10, higher values clipped). Gray marks
unsupported locations. Indices are zero based.}
\label{fig:csc_spatial_localization}
\end{figure*}

Fig.~\ref{fig:csc_spatial_localization} shows two complete CSC visit
pairs, each separated by 42 days: one with an increase and one with a
decrease in SRF. The SLO images provide en-face views of the retina.
In both cases, the region of large displacement in the en-face projection
produced by our model closely matches the region where lesion thickness
changed between visits, regardless of whether the lesion grew or resolved.
This is also true for the B-scans, where large displacement concentrates
on the retinal tissue deformed by the appearing or resolving fluid, whereas
B-scans without lesion change show little displacement.
These displays provide a qualitative aid to inspecting
intervisit differences alongside anatomy and lesion-thickness change maps.

%

\section{Discussion}
\label{sec:discussion}

From a change-detection perspective, our results support treating
intervisit geometry as evidence of change rather than only as a nuisance to
be removed. In the proposed framework, anatomical standardization removes
global pose and background differences, registration converts the residual
intervisit geometry into displacement and divergence maps, and the image
pair retains lesions that appear or resolve without a spatial counterpart.
Clinically, this decomposition supports longitudinal follow-up and review of retinal
diseases by distinguishing activity changes from differences in scan
appearance.

The controlled MARIO comparisons support standardization and combining these forms of evidence:
the proposed method led the five baselines on all four metrics,
including the primary metric, macro-F1.
Most common errors assigned \textit{Reduced} or \textit{Worsened} cases to the
majority \textit{Stable} class. This pattern persists despite improved recall
from our method in all classes, suggesting that weak or localized changes remain difficult across methods.
It also explains why accuracy alone can obscure deficiencies in change
recognition and why class-wise and macro-averaged metrics are needed.

The external-validation results on OLIVES and CSC further support the effectiveness
of the complete pipeline under the specified
external labels, including stronger correlation with continuous SRF change in
CSC. This association links the predicted direction of change to a continuous
measure of fluid change in the external cohort.
The significant differences of our method with respect to the strongest state-of-the-art
method in this external validation setup support the generalizability
and robustness of our approach to new data and diseases.

The ablations showed small but consistent numerical reductions without auxiliary supervision
or divergence, a larger reduction without deformation inputs, and the largest
reduction without anatomical standardization. These results suggest that each of the
proposed components contributes, with the specific ordering indicating that anatomical
standardization and registration-derived inputs contribute more to
performance than the auxiliary loss or divergence channel individually. In change-detection terms, removing
geometric nuisance and supplying estimated geometry as an explicit input
were the two most influential design choices.

Retinal-layer agreement supported the unsupervised registration, with
significant improvements for Reduced and Worsened pairs. Stable pairs
already overlapped closely before registration and required little
correction: their Dice did not change significantly and their ASD
decreased only slightly. The larger corrections for changed pairs are
consistent with our premise that intervisit deformation carries evidence
of activity change rather than only residual misalignment.

The CSC visualization links local displacement patterns to their scan locations
in the en-face view. Inspecting these patterns alongside the paired B-scans and
lesion-thickness change maps showed a close correspondence between the
changes detected by our model and the changes in lesion thickness from one
visit to the next. This analysis suggests that our method is using
clinically relevant information (e.g., lesions) for the prediction of the
change class, instead of spurious, 
changes.

The decomposition underlying the framework is not specific to the retina.
Other change-detection problems also combine geometric nuisance with
changes of interest that themselves have a geometric component, such as
lesion growth in serial brain imaging~\cite{patriarche2004review} and the
anatomical differences quantified by deformation-based
morphometry~\cite{ashburner1998dbm,chung2001dbm}. In such settings,
standardization can remove nuisance variation that is modeled explicitly,
registration can estimate the residual correspondence, and a classifier
can interpret deformation together with appearance. Our experiments
evaluate this decomposition only in retinal OCT, so its benefit in other
domains remains to be tested. The decomposition also has a clear boundary:
structures without a spatial counterpart, such as newly appearing fluid,
and intensity changes without structural displacement are not represented
by deformation and must be captured by the appearance stream.

Despite the generally strong performance of our approach, two main limitations
remain. First, our anatomical standardization stage relies on retinal-layer
segmentation, so its effectiveness partially depends on the segmentation
model. Second, the changes identified by our
registration branch mostly relate to retinal thickness. That is, instead
of highlighting the changes in the lesions, it highlights the area of the
scan which presented a variation in thickness. While the en-face
localization of change remains unaffected by this, it hinders the usability
of the maps for B-scan-level change analysis.
This limitation is
inherent to standard registration approaches, and represents an interesting
area of future research.

Additional future work will extend the current B-scan-pair framework to joint volumetric
modeling, incorporating cross-slice consistency and aggregating local changes
for visit-level assessment. Direct anatomical correspondence annotations would
help distinguish registration effects from changes introduced by
re-segmentation~\cite{rohlfing2012surrogates} and support evaluation of the
spatial features used for classification.

\section{Conclusion}
\label{sec:conclusion}

We framed longitudinal OCT activity-change classification as a change
detection problem in which geometric nuisance must be separated from
disease-related change, and proposed a registration-guided framework that
uses estimated intervisit deformation as evidence of change. The framework trains intervisit registration without
activity labels and then combines its geometric output with image
appearance to classify activity change. On the
three-class MARIO subset, the method achieved a test macro-F1 of
$0.856\pm0.002$ and exceeded the strongest baseline by $0.025$.
Without retraining or fine-tuning, the MARIO-trained dual-stream model
also outperformed the strongest image-based baseline on both CSC and
OLIVES. These results suggest that, when changes
of interest have a geometric component, registration-derived geometry
provides information complementary to image appearance for change
detection.

\begingroup
\raggedbottom

\endgroup

\end{document}